\documentclass[5p]{elsarticle}
\usepackage{xurl}
\usepackage{lineno,hyperref}
\usepackage{amsmath}
\usepackage{amssymb}
\usepackage{amsfonts}
\usepackage{gensymb}
\usepackage{bbm}
\usepackage{bm}
\usepackage[table]{xcolor}
\usepackage{booktabs}
\usepackage{multirow}
\usepackage{tikz}
\usepackage{enumitem}
\modulolinenumbers[5]
\usepackage{makecell}
\usepackage{standalone}
\usepackage{multirow}

\definecolor{stageI}{RGB}{255,255,255}
\definecolor{stageII}{RGB}{245,245,245}
\definecolor{stageIII}{RGB}{235,235,235}

\usepackage{algorithm}      %
\usepackage{algpseudocode}  %

\usepackage{booktabs}
\usepackage{tabularx}
\usepackage{array}
\newcolumntype{Y}{>{\raggedright\arraybackslash}X}

\AtBeginEnvironment{tabular}{\footnotesize}
\AtBeginEnvironment{tabularx}{\footnotesize}

\newcommand{\sub}[1]{\mathrm{#1}}

\usepackage{placeins} %

\usepackage{xcolor}
\usepackage{soul}
\sethlcolor{yellow}

\usepackage{graphicx}
\usepackage{subcaption}
\usepackage{siunitx}
\usepackage{hyperref}

\newcommand{\simu}{\mathrm{sim}}
\newcommand{\expe}{\mathrm{exp}}

\makeatother

\usepackage{here}

\begin{document}

\begin{frontmatter}

\title{Field calibration of a multibody simulation model of a forwarder \\operating in rough terrain}

\author[umu-address]{Arvid Fälldin}
\ead{arvid.falldin@umu.se}
\author[algoryx-address]{Sofi Nordström}
\author[komatsu-address]{Andreas Grönlund}
\author[umu-address]{Mikael Lundbäck}
\author[algoryx-address]{H\aa kan Grahn}
\author[skogforsk-address]{Morgan Rossander}
\author[umu-address]{Erik Wallin}
\author[algoryx-address]{Viktor Wiberg}
\author[umu-address]{Tommy Löfstedt}
\author[umu-address,algoryx-address]{Martin Servin}
\ead{martin.servin@umu.se}
\address[umu-address]{Ume\aa\ University, SE-90187, Ume\aa, Sweden}
\address[algoryx-address]{Algoryx AB, SE-90736, Ume\aa, Sweden}
\address[komatsu-address]{Komatsu Forest AB, SE-90704, Ume\aa, Sweden}
\address[skogforsk-address]{Skogforsk, The Forestry Research Institute of Sweden, SE-75183, Uppsala, Sweden}

\begin{abstract}
    Field data offer a way to calibrate heavy-vehicle simulators when access to the machines and details of their design and control is limited.
    What those measurements reveal depends on which mechanisms dominate the vehicle response under different terrain, loading, and driving conditions. 
    We develop a multibody simulation model of a forestry forwarder to predict vehicle motion and fuel consumption in rough terrain. 
    We calibrate the model by staged Bayesian optimization using routinely logged signals from an open field dataset. 
    The procedure splits calibration into lower-dimensional subproblems based on differences between speed-controlled and torque- or power-limited operation. At a comparable simulation budget, it achieves a lower validation loss than fitting all parameters simultaneously.

    On held-out on- and off-road runs, the relative mean absolute errors are 9\% in driving speed and 12\% in fuel consumption rate. Across the \qty{51}{min}~\qty{9}{s} validation set, the net relative errors in the corresponding totals are 1.6\% and 2.8\%, respectively.
\end{abstract}


\end{frontmatter}

\newpage

\section{Introduction}
Building accurate simulators of commercial forestry machines is challenging.
The machines are large, expensive, and difficult to access for researchers outside of industry.
Even with access to the machines, implementation details such as control strategies and hardware specifications are proprietary, and manufacturers are understandably reluctant to disclose them.
Physics-based simulation offers a way to study the behavior of forestry machines and explore new approaches to planning and control. It has been used to generate training data for machine learning in active suspension control~\cite{wiberg2024}, robotic log handling~\cite{wallin2024}, and terrain traversability prediction~\cite{wallin2022}.

While simulation models of forestry machines have been developed for various applications, few are sufficiently documented, experimentally validated, and accessible for reuse, with realistic vehicle mechanics, powertrain behavior, and energy consumption.

The availability of high-quality field data provided by the recent FORWARD dataset~\cite{Lundbaeck2026} creates an opportunity to address this challenge.
The dataset contains hours worth of structured field experiments from a large commercial forwarder machine operating in both on- and off-road conditions, with sensor recordings of throttle, steering, position, and fuel consumption rate.
These measurements provide a basis for calibrating and evaluating a simulator against open-access field data.

In this work, we present a multibody dynamics simulator of a large commercial forwarder.
The model includes a reduced-order powertrain model, passive bogie balancing implemented as a planetary gear, and a reduced-order model of the steel tracks commonly fitted to the bogies.
This approach retains explicit mechanical representations of components involved in vehicle--terrain interaction while reducing the complexity of the hydrostatic transmission, whose internal control strategies and detailed characteristics are not available for modeling and calibration.
Our main contributions are the following:

\begin{itemize}
    \item A publicly available, reusable forwarder model represented in the open OpenPLX format, including the vehicle geometry, mechanical structure, powertrain representation, and calibrated parameters.
    The model can be inspected, modified, and extended, while simulation execution currently requires the commercial AGX Dynamics engine.
    \item A staged calibration procedure for the forwarder simulator, combining dynamic time warping with Bayes\-ian optimization, using the distinction between speed-controlled and power-limited driving conditions to calibrate different groups of model parameters.
    \item A validation of the calibrated simulator against 51 minutes of held-out field data, showing that it reproduces the machine's driving speed and fuel consumption in both on- and off-road conditions.
\end{itemize}

The resulting model provides a documented and experimentally validated foundation for further research on forestry machine dynamics, automation, and terrain tra\-versability.

\section{Related work}
\label{sec:related}

Physics-based simulation models of forestry machines have been developed for applications including bogie and track design~\cite{Edlund2013}, suspension design and evaluation~\cite{Ismoilov2015}, active suspension control~\cite{wiberg2024}, and terrain traversability prediction~\cite{wallin2022}.
A multibody dynamics model of a bogie-suspended forwarder was developed and evaluated by comparing its predicted vehicle motions with experimental measurements from a standardized test track~\cite{Ismoilov2015}.
The study focused on chassis dynamics and suspension behavior rather than propulsion and energy consumption.
Related work on other types of heavy machinery provides examples of experimentally validated multibody simulations.
Models of a wheel loader interacting with deformable terrain have been developed and validated by comparing simulated and measured vehicle motion, actuator forces, and mechanical work~\cite{Aoshima2025}.
Dynamic time warping was used to quantify discrepancies in bucket trajectories.
The study focused on the simulation-to-reality gap and the influence of terrain-model fidelity, rather than systematic parameter calibration or fuel consumption prediction.

Simulation-based parameter identification has also been investigated for vehicle dynamics models.
Bayesian optimization has been applied to calibrate an eight-degree-of-freedom vehicle model against driving data, considering different parameter groups and optimization strategies~\cite{wang2023auto}.
Simultaneous and sequential Bayesian optimization of wheel geometry and steering control parameters have
been compared using multibody simulations of a rover on deformable terrain~\cite{unjhawala2026codesign}.
The sequential approach achieved comparable traversal times and power consumption at a substantially lower
computational cost.
The present work similarly employs simulation-based optimization, but combines dynamic time warping with
a staged calibration procedure informed by distinct operating regimes to identify parameters of a forestry
forwarder model, including its reduced-order hydrostatic powertrain.

Field measurements have also been used to characterize the interaction between forestry machines and terrain.
CAN-bus (Controller Area Network) measurements of power demand have been shown to provide estimates of rolling resistance and enable assessment of extraction-trail trafficability~\cite{ala2020assessing}.
Whereas this approach infers terrain conditions from measured machine responses, the present work developed a calibrated physics-based model to predict forwarder driving dynamics and fuel consumption under different operating conditions.
\section{Background}
\label{sec:background}

The development and calibration of the forwarder simulator build on computational multibody dynamics and simulation-based parameter estimation. This section briefly introduces the governing principles of constrained multibody dynamics, followed by parameter calibration and Bayes\-ian optimization.

\subsection{Computational multibody dynamics}

The forwarder simulator is implemented in the physics engine AGX Dynamics~\cite{AGX2026}.  It uses a maximal coordinate representation, where each rigid body has independent position and orientation coordinates, and joints, actuators, and frictional contacts are represented by explicit constraints rather than by eliminating degrees of freedom. The governing equations are
\begin{align}
  \label{eq:momentum}
  \bm{M} \dot{\mathbf{v}}  = \bm{f} + \bm{G}_\mathrm{j}^T \bm{\lambda}_\mathrm{j} + \bm{G}_\mathrm{c}^T \bm{\lambda}_\mathrm{c}, & \\
  \label{eq:kinematic_constraint}
  \varepsilon_{\mathrm{j}} \bm{\lambda}_{\mathrm{j}} +
        \eta_{\mathrm{j}} \bm{g}_{\mathrm{j}} +
        \tau_{\mathrm{j}} \bm{G}_{\mathrm{j}} \bm{v} = \bm{u}_{\mathrm{j}}, & \\   \label{eq:limits}
    \bm{\lambda}_\mathrm{min} \leq \bm{\lambda}_\mathrm{j} \leq \bm{\lambda}_\mathrm{max}, &
    \quad \text{and} \quad \\
  \label{eq:contact_constraint}\mathrm{contact\_law(}\bm{g}_{\mathrm{c}},\bm{v}_{\mathrm{c}},\bm{\lambda}_{\mathrm{c}} \mathrm{)}. &
\end{align}
Eq.~\eqref{eq:momentum} is the Newton--Euler equation of motion for a system of $N_\mathrm{b}$ bodies with world frame maximal coordinates $\mathbf{x} = (\bm{x},\bm{q}) \in(\mathbb{R}^{3}\times S^3)^{N_\mathrm{b}}$ (representing orientations using unit quaternions $\bm{q} \in S^3$), velocity $\mathbf{v} = [\bm{v},\bm{\omega}]\in\mathbb{R}^{6N_\mathrm{b}}$, mass matrix $\bm{M} \in \mathbb{R}^{6N_\mathrm{b}\times6N_\mathrm{b}}$, and external force $\bm{f} = (\bm{F},\bm{T})\in\mathbb{R}^{6N_\mathrm{b}}$.
In addition to the external forces,  constraint forces $\bm{G}^T\bm{\lambda}$ act on the system. In Eq.~\eqref{eq:momentum}, the Lagrange multiplier $\bm{\lambda}$ and constraint Jacobian $\bm{G}$ are split into joints and actuators, labeled with $\mathrm{j}$, and into contacts, labeled with $\mathrm{c}$.
Eq.~\eqref{eq:kinematic_constraint} describes kinematic constraints using a generic representation.
An ideal joint can be represented as a holonomic constraint, $\bm{g}_\mathrm{j}(\mathbf{x})=0$, with $\varepsilon_\mathrm{j}=\tau_\mathrm{j}=\bm{u}_\mathrm{j}=0$.
In contrast, a non-ideal joint is modeled using compliance $\varepsilon_{\mathrm{j}}>0$ and viscous damping time $ \tau_{\mathrm{j}}>0$.

A linear or angular motor may be represented by a velocity constraint $ \bm{G}_{\mathrm{j}} \mathbf{v} = \bm{u}_{\mathrm{j}}(t)$ with target speed $\bm{u}_{\mathrm{j}}(t)$, which follows by  $\varepsilon_{\mathrm{j}} = \eta_{\mathrm{j}} = 0$ and $ \tau_{\mathrm{j}} = 1$.
Limits on motor forces and torques are imposed as bounds on the Lagrange multipliers, Eq.~\eqref{eq:limits}. This is used to represent the torque and power limitations of the equivalent motor in Section~\ref{sec:powertrain}.
With $N_\mathrm{j}$ constrained and actuated degrees of freedom we have $\bm{\lambda}_{\mathrm{j}}\in\mathbb{R}^{N_\mathrm{j}}$ and $\bm{G}_\mathrm{j}\in\mathbb{R}^{N_\mathrm{j}\times6N_\mathrm{b}}$.

Contact interactions are represented by unilateral constraints and Coulomb friction, formulated as inequality and complementarity conditions on the normal and tangential contact force, Eq.~\eqref{eq:contact_constraint}.
The active contacts, their gaps, and relative velocities are updated at each simulation timestep through collision detection.

The dynamics system is time-integrated using the SPOOK stepper \cite{Lacoursiere2007}, which is a first-order accurate discrete variational integrator developed particularly for fixed timestep real-time simulation of multibody systems with non-ideal constraints and non-smooth dynamics. Contact friction is approximated using a scaled box friction model, and the constraint equations are solved using a combination of direct and iterative methods.

\subsection{Calibration methods}
Calibration of a multibody dynamics model involves determining parameters such that the simulated system reproduces the measured behavior of the physical system. Some parameters can be obtained from direct measurements or component specifications, while others must be estimated from observed system responses.

Two common approaches to dynamic parameter identification are equation-error and simulation-error methods~\cite{lee2024robot}. Equation-error methods evaluate how well measured states satisfy the governing equations of motion, whereas simulation-error methods compare measured responses with those obtained by forward simulation. The latter directly evaluates the predictive behavior of the simulator but requires repeated simulations and can be sensitive to differences in initial conditions and event timing. In this study, we use simulation-error calibration to minimize discrepancies between simulated and measured driving speed and fuel consumption.

\subsection{Bayesian optimization}

Bayesian optimization (BO) is a global, derivative-free method for optimizing objective functions that are expensive to evaluate~\cite{frazier2018tutorial}. In our case, a single evaluation means simulating every experiment in the training set, and derivatives of the resulting score with respect to the model parameters are not available.

BO replaces the expensive objective function with a cheap probabilistic surrogate, typically a Gaussian process (GP), fitted to the parameter sets evaluated so far.
The surrogate predicts both the expected loss at an untested parameter set and how uncertain that prediction is.
An acquisition function uses these two predictions to pick the next parameter set to simulate.
It balances exploring regions where the surrogate is uncertain against exploiting regions it predicts to be good.
Because fitting the surrogate is cheap compared with running the simulator, BO typically finds good parameters in far fewer simulations than alternatives such as random or grid search.  In our study, we used the Adaptive Experimentation Platform (Ax) Python library~\cite{olson2025ax}, which supports BO with parallel evaluations. Further details on the BO configuration are provided in \ref{appendix:bo_details}.

\section{Reference vehicle and field data}
\label{sec:vehicle}

\subsection{Reference vehicle}
The reference vehicle used in this study was a Komatsu 895 forwarder, with a total length of approximately \qty{11}{m} and an estimated unloaded mass of approximately \qty{35}{t}, including the bogie tracks.
The vehicle consists of two chassis, connected by an articulated joint. The front chassis houses the operator cabin, the diesel engine, and the hydrostatic motor, while the rear chassis holds the crane and cargo compartment.
Eight wheels are distributed across four bogies, with two bogies on each chassis. The diesel engine powers a hydrostatic transmission, connected to a mechanical drivetrain that distributes power to the wheels. The diesel engine and hydrostatic transmission are referred to collectively as the hydrostatic drive.
During most of the experiments, each bogie was equipped with steel tracks, as commonly used on both soft and firm, rocky terrain.
The tracks add approximately \qty{1000}{\kilogram} per bogie and improve traction and obstacle traversal by bridging the gap between the wheels.

The articulation joint is actuated in one degree of freedom, controlling the relative yaw angle between front and rear chassis. Further, the articulation joint allows for moderate relative roll angles, but constrains the two chassis to have zero relative pitch.

\subsection{Field data collection} \label{sec:field_data_collection}
The reference data used for calibration and validation were collected from the same forwarder during two field campaigns at Märrviken and Björsjö in central Sweden, in October 2023 and September 2024, respectively.
The dataset as a whole is publicly available and described in detail in Ref.~\cite{Lundbaeck2026}.

For the calibration, we primarily used a subset of the dataset referred to as the ``structured experiments'' rather than data from regular operations.
These structured experiments are short (\qty{23}{s}--\qty{12}{min}) episodes with a defined start- and endpoint, where the operator was given clear instructions on how to drive, \textit{e.g.}, ``drive straight from A to B, over the obstacle, with 40\% throttle'', and their well-defined structure made it possible to recreate them in simulation with good precision.

\begin{figure}
    \centering
    \includegraphics[width=0.9\linewidth]{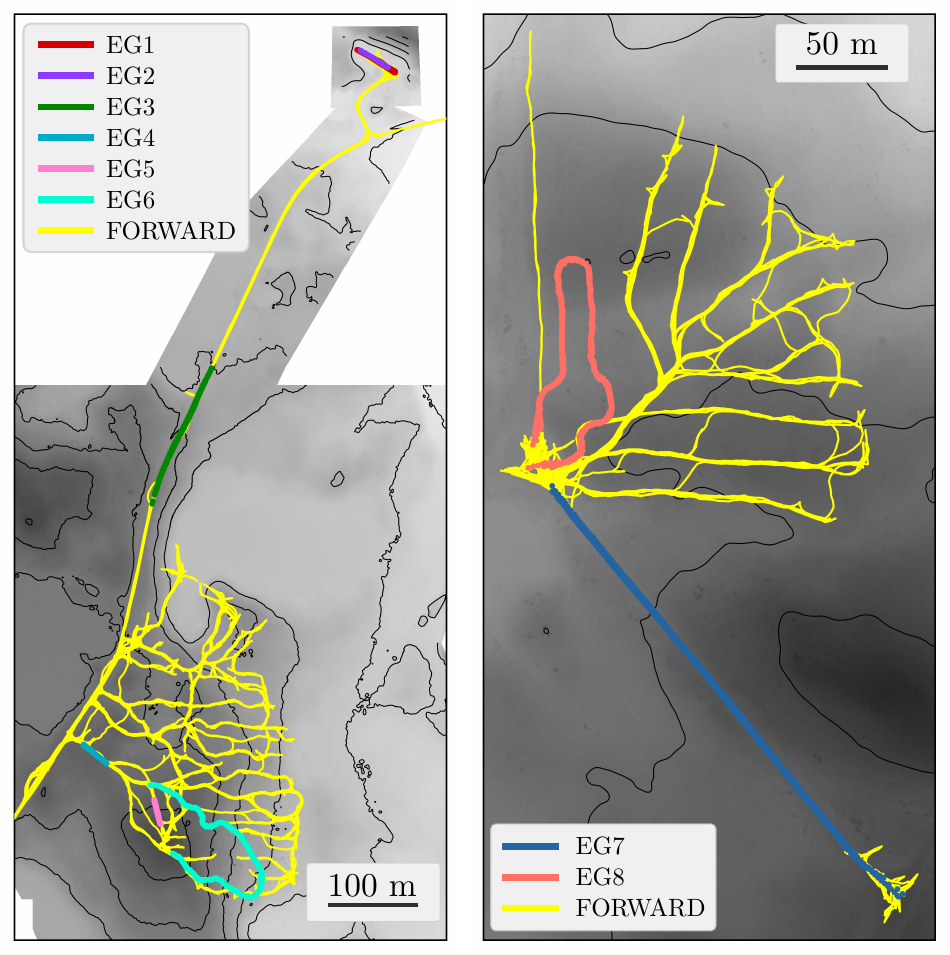}
    \caption{Forwarder trajectories from the 2023 (left) and 2024 (right) campaigns. The route of each experiment group is shown in color. Black contour lines show elevation in steps of \qty{5}{m}.}
    \label{fig:maps}
\end{figure}

\begin{figure*}[t]
    \centering
    \includegraphics[width=1.0\linewidth]{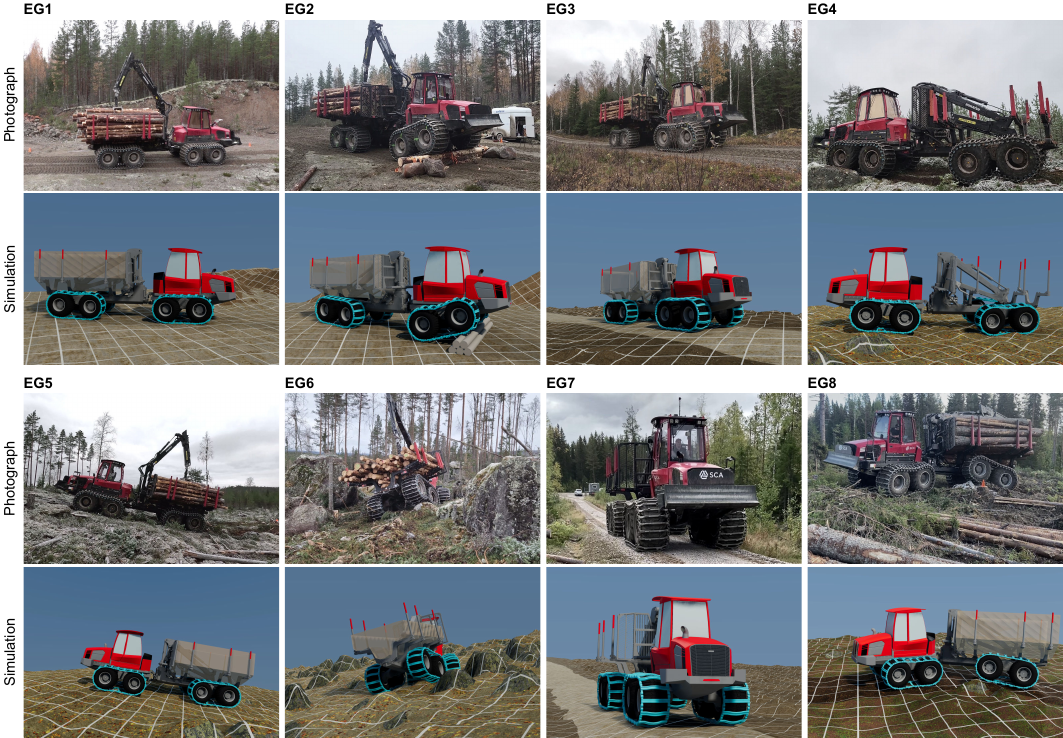}
    \caption{Representative field experiments (upper row of each block) and the
    corresponding AGX Dynamics simulations (lower row) for experiment groups
    EG1--EG8: EG1, sand, full load; EG2, sand with a timber bundle obstacle,
    full load; EG3, gravel uphill, full load; EG4, flat terrain, empty;
    EG5, uphill terrain, full load; EG6, difficult rocky and hilly terrain,
    half load; EG7, gravel road, empty; EG8, terrain test circuit, full load.
    The forwarder was equipped with bogie tracks in all eight experiment groups. Field
    images are still frames from video recordings at M\"arrviken (EG1--EG6,
    2023) and Bj\"orsj\"o (EG7--EG8, 2024).
    Corresponding videos are available at
\url{https://publications.digitalphysics.se/forwarder-calibration/}.}
  \label{fig:forward_comparison}
\end{figure*}

The routes covered by the structured experiments are shown in Figure~\ref{fig:maps}, along with
trajectories showing the entire FORWARD dataset.
The experiments have been sorted into eight experiment groups (EG1--EG8) based on their location, as many experiments were repetitions of the same route but run with a different configuration, \textit{e.g.}, empty load \textit{vs.}\ full load.
Figure~\ref{fig:forward_comparison} illustrates the eight experiment groups through representative field experiments and their simulated counterparts.
Videos comparing the field experiments and their simulated counterparts for all eight experiment groups are available on the companion website:
\url{https://publications.digitalphysics.se/forwarder-calibration/}.
The experiments included three payload configurations: empty, half-full, and full-load (approximately \qty{20}{t} for the full load).
The full load was weighed using a timber truck's crane scale, whereas the half load was obtained by counting logs and therefore had an uncertain mass.
A summary of the eight groups is found in \ref{app:experiments}.

The forwarder can be operated in several transmission modes, which differ in the diesel engine's operating rpm, fuel consumption, and driving speed.
The drivers were instructed to use the ``W1'' work mode in all structured experiments. Since the transmission mode is not part of the FORWARD dataset, deviations from W1 cannot be detected from the data alone (see Section~\ref{sec:results_obstacle}).

The dataset categorizes the ground surface as either \textit{gravel}, \textit{sand}, or \textit{terrain}. Gravel and sand showed similar vehicle responses and were both relatively compact surfaces. In the following, gravel and sand are collectively referred to as \textit{on-road}, while terrain is referred to as \textit{off-road}.

\subsection{Available measurements and vehicle information}
The machine manufacturer provided time-series data from the onboard sensors, including a global navigation satellite system (GNSS) receiver with real-time kinematic (RTK) positioning, an inertial measurement unit (IMU) mounted on the front chassis, and internal sensors for measuring the driver's throttle and steering commands.
Only the pose of the front chassis was recorded, not the relative articulation angle.
The machine lacked fuel flow sensors, and the instantaneous fuel consumption rate was estimated by the machine's onboard system using the fuel injector's opening time, temperature, and pressure.
Neither the estimation model nor its input signals were made available to the authors; only the estimated fuel consumption rates were shared.
The vehicle time-series signals used in this study were sampled at \qty{5}{Hz}.

The machine manufacturer provided CAD models of the machine's geometry, but not the masses and mass distribution of its individual components.
The detailed implementations of the machine's internal control systems were proprietary and were not disclosed to the authors.

In addition to the onboard sensors, we mounted IMUs on each wheel and used them to estimate slip and effective wheel radius. These signals were synchronized with the onboard sensor data and are also part of the FORWARD dataset.

Terrain elevation data were obtained from aerial laser scanning of the field sites, as described in Ref.~\cite{Lundbaeck2026}.
Converting the point cloud data to a heightfield representation can smooth out sharp features, such as rocks, that have a large impact on vehicle dynamics. To mitigate this, we manually segmented large rocks along the experiment routes and masked them during filtering to preserve their shape.

\section{Forwarder simulator}
\label{sec:simulator}

The forwarder simulator combines a multibody dynamics representation of the vehicle's mechanical structure with reduced-order models of propulsion, drivetrain losses, and fuel consumption. The model represents the articulated chassis, bogie suspensions, drivetrain, wheels, and tracks as interconnected mechanical subsystems, while approximating the combined diesel engine and hydrostatic transmission by an equivalent torque- and power-limited motor. This distinction reflects both the mechanical processes relevant to vehicle motion and the limited availability of detailed information about the machine's proprietary powertrain and control systems.

The model is designed to reproduce vehicle motion and fuel consumption under the operating conditions represented in the FORWARD dataset, using a limited set of calibration parameters.
Terrain geometry is represented by a rigid heightfield, while terrain deformation and detailed wheel--soil mechanics are not explicitly modeled.
The following sections describe the mechanical architecture, propulsion and energy models, wheel and track representations, and the treatment of load and terrain.

\subsection{Multibody dynamics model} \label{sec:mbd_model}

\begin{figure}
    \centering
    \includegraphics[width=0.85\linewidth]{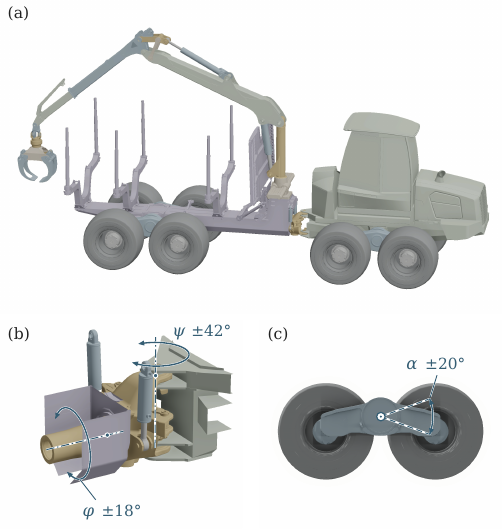}
    \caption{Multibody model of the Komatsu 895 forwarder. (a) Overview of the mechanical structure, with the major mechanical components distinguished by color. (b) Articulation joint connecting the front and rear chassis, allowing actuated relative yaw ($\psi$) and passive relative roll ($\varphi$) about spatially separated axes. (c) Bogie assembly with a rotational degree of freedom ($\alpha$) and configured angular limits of ±20°.}
    \label{fig:forwarder-mbd}
\end{figure}

The forwarder model was constructed from CAD geometry provided by the manufacturer and consists of 28 rigid bodies interconnected by mechanical joints and constraints. The model represents the articulated front and rear chassis, four bogies, and eight wheels, preserving the main mechanical degrees of freedom relevant to vehicle motion over uneven terrain. See Figure~\ref{fig:forwarder-mbd} for an illustration. During calibration, the crane was represented as a single rigid body locked in its transport position, since the dataset lacks the measurements required for detailed calibration.

The manufacturer did not provide the masses or mass distribution of the individual components, which therefore had to be estimated.
The manufacturer's specification lists a vehicle mass of \qty{25}{t}~\cite{web:komatsu895:specs}, excluding the tracks, the blade, and chassis reinforcements fitted to the reference machine.
The owner estimated the actual mass to be approximately \qty{31}{t}, excluding the bogie tracks and timber load. Including the four bogie tracks, the vehicle mass was approximately \qty{35}{t}, consistent with the FORWARD dataset description~\cite{Lundbaeck2026}.

Rather than identifying the masses of all 28 rigid bodies individually, we estimated a nominal mass distribution (\ref{appendix:mass_distribution}) and individual body masses were scaled proportionally, and their inertia tensors were computed from the geometry assuming uniform density.
The four bogie tracks were treated separately, each with a mass of 1078 kg.
To assess sensitivity to the assumed mass distribution, we redistributed up to 10\% of the total mass between the two chassis in the calibrated simulator and found negligible changes in the calibration objective.

The timber load was modeled as rigidly attached to the rear chassis, with mass, center of mass, and inertia tensor determined by the load configuration. The three configurations---empty, half-full, and fully-loaded---are described in Section 4.2. The uncertain mass of the half-full load, $m_\text{half}$, is treated as a calibration parameter.

The model was described using OpenPLX, an open-source, declarative language for representing mechanical systems through rigid bodies, joints, geometry, and physical parameters.
The OpenPLX description was instantiated in AGX Dynamics through a mapping interface.
This separation makes the model's mechanical structure and parameters available for inspection, modification, and reuse independently of the original modeling environment.
The model is publicly available through AGX Cave~\cite{AGXCave-paper-2026}, although executing the simulator currently requires the commercial AGX Dynamics engine.

\subsubsection{Wheels and bogie tracks}
Each bogie has two wheels with high-pressure tires enclosed by a steel track.
The wheels were modeled as rigid bodies using AGX's \texttt{TwoBodyTire} model, and each track was represented by the reduced-order track model in AGX Dynamics~\cite{AGX2026}.
Rather than representing all individual track links, the model uses a compact multibody representation with additional contact bodies between the wheels.
The model accounts for the tracks' additional mass and contact geometry, as well as their resistance to stretching and bending.
Contact and friction constraints transmit forces between the tracks, wheels, and terrain.
The number of degrees of freedom depends on the wheel configuration rather than the number of track links, substantially reducing computational cost.

Most of the FORWARD dataset was collected with the forwarder equipped with bogie tracks, and we therefore put most effort into calibrating the simulator for this configuration.
However, because the two configurations share most of their parameters, the track-equipped calibration serves as a strong starting point, and only two additional parameters need to be estimated for the track-free case.
The procedure and results for the track-free case are described in~\ref{appendix:track_free}.
\subsection{Control}
\label{sec:control}

\begin{figure}[h]
    \centering
    \begin{subfigure}{0.99\columnwidth}
        \includegraphics[width=\textwidth]{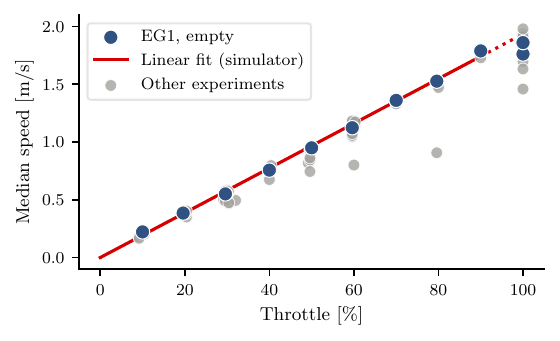}
    \end{subfigure}
    \caption{Median throttle vs.\ median speed for all 79 structured experiments driven in the correct transmission mode (experimental data only, no simulation). The data indicate a linear relation between throttle and target speed. Runs from EG1 with empty load (dark blue) with throttle $\leq$90\% were chosen as the basis for a linear fit (red line, dotted where extrapolated).
    }
    \label{fig:throttle_vs_speed}
\end{figure}

The experimental data show an approximately linear relationship between throttle input and driving speed (Figure~\ref{fig:throttle_vs_speed}), so the normalized throttle, $u \in [0,1]$, was mapped in simulation to a target speed using
\begin{equation}
    v_\sub{target} = u\, v_\sub{max},
    \label{eq:throttle_speed_conversion}
\end{equation}
where $v_\sub{max}$ is the target speed at full throttle.
We estimated $v_\sub{max} = \qty{1.93}{\metre\per\second}$ by linear regression on
the empty-load EG1 runs with throttle inputs up to 90\%, consistent with the manufacturer's specified maximum off-road speed of \qty{7}{km\per\hour}~\cite{web:komatsu895:specs}.
We excluded runs at 100\% throttle because the speed appeared to plateau above 90\%---possibly because a control system engaged or the machine reached its power limit.

The forwarder has articulated steering, with the joint limited to $\pm 42^{\circ}$.
We modeled this with an angular-velocity motor that tracks a commanded articulation rate; we approximated the mapping from driver input to commanded turning rate with a linear gain and a
deadband, calibrated roughly on a set of turning experiments.
Since the validation experiments use a path-tracking controller  (Section~\ref{sec:experiment_reproduction}), this calibration does not affect the results, but we include it in the released model for completeness.

\subsection{Powertrain}
\label{sec:powertrain}
\begin{figure}[h]
    \centering
    \includegraphics[width=0.99\linewidth]{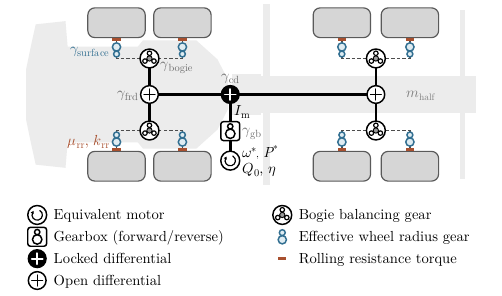}
    \caption{Schematic top view of the simulated drivetrain of the Komatsu 895 forwarder, superimposed on a simplified vehicle outline (not to scale). Solid black lines represent drivetrain shafts, each with rotational inertia ($I_m$), whereas dashed lines indicate idealized rotational couplings within the bogies without separate shaft inertia. Blue symbols denote virtual gearing used to represent the effective wheel radius, while terracotta markers indicate rolling resistance torques. Parameter labels use matching colors, and identical component symbols share the same model parameters.}
    \label{fig:drivetrain_schematic}
\end{figure}

The powertrain model combines an equivalent motor with torque and power limits, an explicit mechanical drivetrain, and simplified representations of effective wheel radius, rolling resistance, and fuel consumption.
It represents only the W1 transmission mode used in the structured field experiments (Section \ref{sec:field_data_collection}).
The model is illustrated in Figure \ref{fig:drivetrain_schematic}.

\subsubsection{Equivalent motor}
The real forwarder uses a diesel engine coupled to a hydrostatic transmission, allowing driving speed to vary largely independently of engine speed~\cite{geimer2020mobile}.
We approximate their combined effect by an equivalent motor, implemented as a velocity constraint whose torque--speed limits are identified from data.
The fuel consumption rate is estimated from the power $P_\sub{m} = \tau\omega_\sub{m}$ delivered by the equivalent motor,
\begin{equation}
    q_\sub{fuel} = q_{0} + \frac{P_\sub{m}}{\eta\rho},
    \label{eq:power2fuel}
\end{equation}
where $q_0$ is a constant baseline fuel rate, $\eta$ is the overall powertrain efficiency, and $\rho$ is the volumetric energy density of diesel.
We fix $\rho = \qty{38}{MJ/l}$ and calibrate $\eta$ and $q_0$.

\begin{figure}[h]
    \centering
    \includegraphics[width=0.99\linewidth]{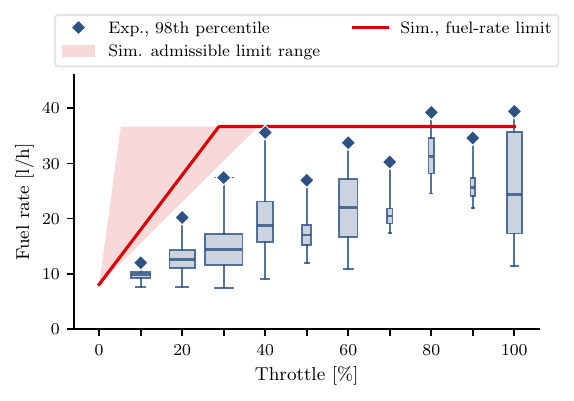}
    \caption{Measured fuel rate versus throttle level for all structured experiments. Boxes show the median and interquartile range at each throttle level and whiskers the 2nd--98th percentile range. Box widths are proportional to the square-root of the number of samples at each throttle level. The solid red line shows the fuel-rate ceiling of the calibrated simulator. The shaded red area corresponds to the range of $\omega^*$ values that scored similarly on the calibration objective.}
    \label{fig:power_curve}
\end{figure}

Figure~\ref{fig:power_curve} shows the measured fuel rate from all structured experiments, grouped by throttle level.
At low throttle, peak fuel rate rises with throttle, as expected---driving faster takes more power.
Above roughly 40\% throttle, however, the 98th percentile plateaus, indicating the powertrain reaching a maximum power output.
Motivated by this, together with the constraint that the torque must be bounded as the motor speed $\omega_\sub{m}$ approaches zero, we assume the following form for the equivalent motor's power limit curve:
\begin{equation}
    P_\text{max}(\omega_m) = \min\left(P^*\frac{\omega_m}{\omega^*},\; P^*\right),
    \label{eq:power_limit}
\end{equation}
where $P^*$ is the maximum power, reached at the transition speed $\omega^*$. The power-limit is converted into a torque limit $\tau_\text{max}(\omega_m) = P_\text{max}(\omega_m)/\omega_m$ for the equivalent motor constraint.

The experimental observations motivate the functional form of Eq.~\eqref{eq:power_limit}, but are insufficient to directly identify its parameters: Transient effects (e.g. accelerations) could push the peak fuel rate above its steady-state ceiling for some throttle levels, while the experiments may never have reached the power limit for others.
We therefore calibrated $P^*$ and $\omega^*$.

The data determined $P^*$ but only bounded $\omega^*$ from above, so a range of values (shaded red area in Figure~\ref{fig:power_curve}) scored similarly on the calibration objective.
Within this range, we selected the $\omega^*$ for which the simulator's maximum tractive force,
\begin{equation}
    F_\text{max} = \frac{P^*}{\omega^*}\frac{\gamma_\sub{tot}}{R},
\end{equation}
equals the \qty{262}{kN} reported by the manufacturer~\cite{web:komatsu895:specs}. Here, $R$ is the wheel radius and $\gamma_\sub{tot}$ the total gear ratio, both are defined in Section~\ref{sec:drivetrain}.
The red curve in Figure~\ref{fig:power_curve} shows the simulator's resulting fuel-rate ceiling, obtained by combining Eqs.~\eqref{eq:throttle_speed_conversion}, \eqref{eq:power2fuel}, and~\eqref{eq:power_limit} with the relation between motor speed and driving speed in Section~\ref{sec:drivetrain}.

\subsubsection{Drivetrain}\label{sec:drivetrain}
The equivalent motor is connected to the center differential through a forward/reverse gearbox. The center differential distributes power to the front and rear differentials, which drive the wheels through the bogie gear trains. The motor's angular velocity $\omega_\sub{m}$ is related to the steady-state driving speed $v$ by
\begin{equation}
    v = \frac{R\omega_\sub{m}}{\gamma_\sub{tot}},
    \label{eq:speed_to_engine_vel}
\end{equation}
where $R$ is the wheel radius and $\gamma_\sub{tot}$ is the total input-to-output gear ratio.

Driving torque tends to pitch the bogies, redistributing
the normal loads between their wheels.
To counteract this effect, passive bogie balancing systems
based on planetary gears have been developed~\cite{NAF:2024,Okubo:patent}.
The reference forwarder is reportedly equipped with such
a system, which we therefore include in the simulation model.
The sun gear is fixed to the bogie swing, the carrier is driven by the differential, and the ring gear drives the wheels. Their angular velocities satisfy
\begin{equation}
    N_\sub{s}\omega_\sub{s} + N_\sub{r}\omega_\sub{r} - (N_\sub{s} + N_\sub{r})\omega_\sub{c} = 0
    \label{eq:planetary_gear_eom},
\end{equation}
where $N_\sub{s}$ and $N_\sub{r}$ are the sun and ring gear tooth counts, and $\omega_\sub{s}$, $\omega_\sub{r}$, and $\omega_\sub{c}$ their angular velocities. Bogie balancing requires $N_\mathrm{r}/N_\mathrm{s} = R/h$, where $h$ is the vertical distance from the wheel axles and bogie pivot.
For steady driving on flat terrain, the bogie swing is stationary ($\omega_\sub{s}=0$), giving
\begin{equation}
    \gamma_\mathrm{bogie} = \frac{\omega_\sub{c}}{\omega_\sub{r}} = \frac{N_\mathrm{r}}{N_\sub{s} + N_\mathrm{r}} = \frac{R}{R + h}.
\end{equation}
The total gear ratio is therefore
\begin{equation}
\gamma_\sub{tot} = \gamma_\sub{gb}\gamma_\sub{cd}\gamma_\sub{frd}\gamma_\sub{bogie},
\label{eq:total_gear_ratio}
\end{equation}
where the subscripts denote the gearbox, center differential, and front/rear differentials (assumed identical).

The drivetrain shafts are assigned equal moments of inertia, $I_\sub{m}$.
Since the equivalent motor's torque limits and $I_\sub{m}$ are unknown, the intermediate gear ratios are not independently identifiable from the available data. We therefore set $\gamma_\sub{frd} = \gamma_\sub{cd} = 5$, $\gamma_\sub{gb}=\pm1$ and $I_\sub{m}=\qty{1}{kg\,m^2}$.
As in the real experiments, the center differential is locked and the front and rear differentials open.

\subsubsection{Effective wheel radius} \label{sec:effective_radius}
The rigid-terrain model cannot fully reproduce the effects of tire deformation, wheel slip, and uncertainties in the terrain geometry on the relation between wheel rotation and distance traveled.
Comparison of measured wheel rotations and traveled distance indicates negligible slip in the on-road experiments, whereas the off-road data do not allow slip to be distinguished from errors in the estimated traveled distance.
We therefore represent these effects by an effective wheel radius $R_\mathrm{eff}$.
Rather than changing the wheel geometry, which would affect ground clearance and contact conditions, we introduce an additional drivetrain gear ratio $\gamma_R=R/R_\mathrm{eff}$. This modifies the idealized speed relation in Eq.~\eqref{eq:speed_to_engine_vel} to $v = R\omega_\mathrm{m}/(\gamma_\mathrm{tot}\gamma_R)
 = R_\mathrm{eff}\omega_\mathrm{m}/\gamma_\mathrm{tot}$.
The correction does not alter the equivalent motor's target angular velocity or its torque--power limits.

\begin{figure}
    \centering
    \begin{subfigure}{0.99\columnwidth}
        \includegraphics[width=\textwidth]{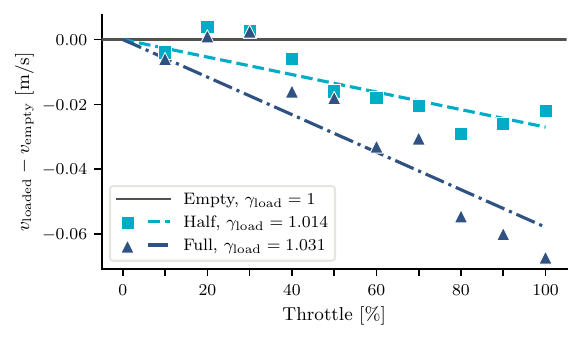}
    \end{subfigure}
    \caption{Effect of timber load on the steady-state driving speed in the EG1 sand-pit runs (experimental data only, transmission mode W1, start and end of each run excluded). Markers show the median speed of the loaded machine minus that of the empty machine at the same throttle level. Lines show what the simulator uses.}
    \label{fig:load_speed}
\end{figure}

The EG1 experiments show that steady driving speed decreases with increasing timber load across a range of target speeds (Figure~\ref{fig:load_speed}). This effect cannot be explained solely by power limitations and may arise from tire deformation or wheel slip. We therefore factorize the correction into surface- and load-dependent components,
\begin{equation}
    \gamma_R = \gamma_\sub{surface}\gamma_\sub{load}.
    \label{eq:eff_radius}
\end{equation}
The load-dependent factor $\gamma_\sub{load}$ is estimated from EG1, while separate surface factors $\gamma_\sub{surface}$ for on-road and off-road conditions are determined by calibration. In the published model, the discrete multipliers are replaced by a linear model, $\gamma_\sub{load} = 1 + k_\sub{load} m_\sub{load}$, with $k_\sub{load} = \qty{1.5e-6}{kg^{-1}}$ to model the effects of an arbitrary load mass $m_\sub{load}$.

\subsubsection{Rolling resistance} \label{sec:resistance_fuel}
Rolling resistance and drivetrain losses are approximated by a resistive torque applied at the wheel axles,
\begin{equation}
    \tau_\sub{rr} = -\mu_\sub{rr} (1 + k_\sub{rr}\omega_\sub{w}) N R,
    \label{eq:rolling_resistance}
\end{equation}
where $N$ is the normal force on the axle, $R$ is the wheel radius, $\omega_\sub{w}$ is the wheel's angular velocity, and $\mu_\sub{rr}$ and $k_\sub{rr}$ are resistance parameters. The dependence on vehicle load is captured through the normal force, $N$.
Using separate resistance parameters for on-road and off-road conditions did not improve model accuracy.

Since the measured steering commands are not used, we do not calibrate the articulation joint's friction coefficients.
Because of this, the articulation joint does not draw power from the equivalent motor and its contribution is not included in the fuel consumption model in Eq.~\eqref{eq:power2fuel}.

\begin{table*}[t]
    \centering
    \caption{Summary of the simulation model parameters included in the parameter identification stages. \textit{Stage} indicates in which stage (I--III) the parameter is calibrated. The range for $\omega^*$ corresponds to \qty{0.1}{m/s}--\qty{1.9}{m/s} in driving speed.}
    \label{tab:calibration_parameters}
    \begin{tabularx}{\textwidth}{l Y c c c c l}
        \toprule
        Parameter &
        Description &
        Unit &
        Range &
        Optimal value \textbf{(used)}&
        Stage &
        Defined in \\
        \midrule

        \rowcolor{stageI}
        $\gamma_\text{on-road}$
        & On-road effective wheel radius ratio
        & --
        & [0.94, 1.25]
        & 1.00
        & I
        & Section \ref{sec:effective_radius} \\[4pt]

        \rowcolor{stageI}
        $\gamma_\text{off-road}$
        & Off-road effective wheel radius ratio
        & --
        & [0.94, 1.25]
        & 1.06
        & I
        & Section \ref{sec:effective_radius} \\[4pt]

        \rowcolor{stageII}
        $\mu_\sub{rr}$
        & Static rolling resistance friction coeff.
        & --
        & [0.0, 0.3]
        & 0.096
        & II
        & Eq.\eqref{eq:rolling_resistance} \\[4pt]

        \rowcolor{stageII}
        $k_\sub{rr}$
        & Dynamic rolling resistance friction coefficient
        & \unit{s}
        & [0.0, 0.5]
        & 0.175
        & II
        & Eq.\eqref{eq:rolling_resistance} \\[4pt]

        \rowcolor{stageII}
        $q_0$
        & Constant fuel rate
        & \unit{l/h}
        & [6.6, 11.0]
        & 8.06
        & II
        & Eq.\eqref{eq:power2fuel} \\[4pt]

        \rowcolor{stageII}
        $\eta$
        & Powertrain efficiency
        & --
        & [0.2, 0.8]
        & 0.483
        & II
        & Eq.\eqref{eq:power2fuel} \\[4pt]

        \rowcolor{stageII}
        $m_{\text{half}}$
        & Half timber load mass
        & t
        & [8.0, 12.0]
        & 8.58
        & II
        & Section \ref{sec:mbd_model}\\[4pt]

        \rowcolor{stageIII}
        $\omega^*$
        & Power saturation speed
        & \unit{rad/s}
        & [2.6, 48.8]
        & 14.2
        & III
        & Eq.~\eqref{eq:power_limit}\\[4pt]

        \rowcolor{stageIII}
        $P^*$
        & Equiv. motor's maximum power
        & \unit{kW}
        & [80, 214]
        & 146
        & III
        & Eq.~\eqref{eq:power_limit}\\[4pt]

        \bottomrule
    \end{tabularx}
\end{table*}

\subsection{Terrain model} \label{sec:terrain}
The terrain is represented by a rigid, static heightfield in AGX Dynamics, with elevations defined on a regular grid. This captures the effects of slopes, surface irregularities, rocks, and boulders on vehicle motion, while neglecting terrain deformation and rut formation.

Ground effects not captured by the rigid-terrain model are approximated through the effective wheel radius and rolling resistance parameters (Eqs.~\eqref{eq:eff_radius} and~\eqref{eq:rolling_resistance}), with separate effective wheel radius parameters for on-road and off-road conditions.

\section{Calibration and validation}
The selected parameters of the forwarder model described in
Section~\ref{sec:simulator} are calibrated against field
measurements of driving speed and fuel consumption.
We exploit differences in parameter sensitivity across
operating regimes to decompose the calibration problem into
three lower-dimensional optimization problems.
The calibrated simulator is then validated against field
experiments not used for calibration.

\subsection{Calibration problem}
Let $X^\expe_i$ denote the matrix of recorded time-series signals (driving speed, fuel rate, position, and orientation) from the $i$th field experiment, and $U^\expe_i$ the corresponding time-series control signals (throttle position and gear).
We formulate the calibration problem as
\begin{align}
    \begin{split}
    \min_{\theta\in\Theta}\; &\frac{1}{W}
    \sum_{i=1}^{E} w_i\,
    \mathcal{L}(X^\simu_i, X^\expe_i) \\
    X^\simu_i &= \sub{simulator}
    (\theta; X^\expe_{i,0}, U^\expe_i),
    \label{eq:full_opt_problem}
    \end{split}
\end{align}
where $X^\expe_{i,0}$ is the initial state of the $i$th field experiment,
$\theta$ is the vector of calibration parameters and $\Theta$ is the admissible parameter space defined by the bounds in Table~\ref{tab:calibration_parameters}.
The loss function, $\mathcal{L}$, quantifies the discrepancy
in driving speed and fuel rate, as detailed in Section~\ref{sec:objective_function}.
The weight $w_i$ is the distance traveled in experiment $i$, giving greater influence to longer routes irrespective of driving speed.
Normalization by $W = \sum_{i=1}^{E} w_i$ makes the objective a weighted average over the $E$ calibration experiments.
The procedure for reproducing the field experiments in simulation is described next.

\subsection{Reproduction of field experiments}
\label{sec:experiment_reproduction}
To reproduce a field experiment in simulation, we extracted
a patch of the terrain model covering the
driven route and initialized the machine at the recorded
position and heading, with the corresponding load
configuration.
Since only the front chassis pose was recorded, the
operators were instructed to start each experiment with
zero articulation angle, which we also assumed in simulation.

The recorded throttle signal was replayed in real time
and converted into a target speed for the equivalent motor
using Eqs.~\eqref{eq:speed_to_engine_vel} and~\eqref{eq:throttle_speed_conversion}.
If the simulation outlasted the field experiment, the median
throttle value of the experiment was used for the remaining
time.
Rather than replaying the recorded steering commands, which
could cause the simulated trajectory to diverge from the
measured route, we used a follow-the-carrot path-tracking
algorithm with equally spaced waypoints along the measured
route (see \ref{appendix:path_tracking}).
This enables comparison of the machine dynamics under
similar terrain conditions.

The simulation terminated when the machine reached or
missed the goal position, or when the elapsed time exceeded
twice the duration of the field experiment.

\subsection{Simulation--experiment comparison}
\label{sec:sim_exp_comparison}
To evaluate the loss function, $\mathcal{L}$, we first spatially align the simulated and experimental signals and then quantify the differences in driving speed and fuel rate.

\subsubsection{Signal alignment and preprocessing}
\label{sec:preprocessing}
The simulated and experimental signals differ
in sampling rate and duration.
Since the machines may progress along the route at
different rates, we aligned the signals by position rather
than time.
This allowed us to compare the dynamic response of the
machines at corresponding locations along the route.

\begin{figure}
    \centering
    \includegraphics[width=1.0\linewidth]{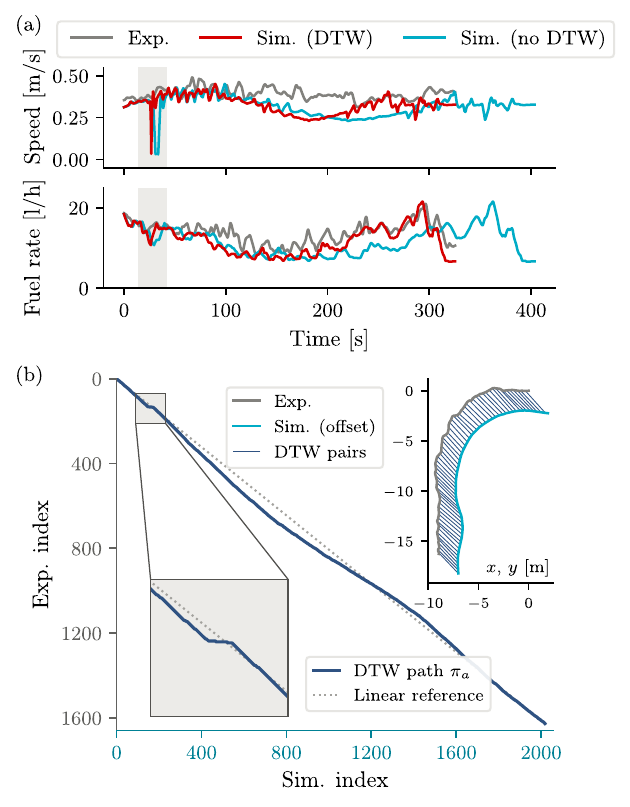}
    \caption{Position-based DTW alignment for a poorly
    calibrated parameter set.
    (a)~Speed and fuel rate with and without alignment.
    (b)~Alignment path $\pi_a$ with a zoomed detail (lower
    inset; shaded, as the corresponding interval in (a)) and
    the corresponding position pairs along part of the route
    (upper inset).}
    \label{fig:dtw}
\end{figure}

We first downsampled the simulated signals from 60 Hz to
5 Hz using average pooling to match the experimental
sampling rate.
We then used Dynamic Time Warping (DTW)~\cite{sakoe1978} to establish
a correspondence between the simulated and experimental
positions in the horizontal plane, using Euclidean
distance as the distance metric.
The resulting alignment path was then applied to all
signals, including driving speed and fuel rate, as
illustrated in Figure~\ref{fig:dtw}.
Deviations from a straight alignment path (Figure~\ref{fig:dtw}b) reflect
local differences in progress along the route.
Horizontal and vertical segments correspond to
intervals in which one machine makes little or no
spatial progress relative to the other.
For a well-calibrated simulator, the required
alignment correction is typically small.

Let $\pi_a = \{(i_k,j_k)\}_{k=1}^{K}$ denote the
alignment path between experimental and simulated
sample indices.
For a variable $z$, the aligned signals are given by
\begin{equation}
    z_k^{\expe,\mathrm{sync}} = z_{i_k}^{\expe}
    \quad \text{and} \quad
    z_k^{\simu,\mathrm{sync}} = z_{j_k}^{\simu},
    \quad k=1,\ldots,K.
    \label{eq:aligned_signals}
\end{equation}

Following alignment, the signals were smoothed using
a centered moving average.
The simulated motor power was converted to fuel rate
using Eq.~\eqref{eq:power2fuel}, and the measured horizontal GNSS speed
was corrected using the front chassis pitch angle to
estimate the tangential driving speed.

To obtain dimensionless quantities, both simulated and
experimental signals were standardized using z-score
normalization.
For each variable $z$, we defined
\begin{equation}
    \tilde{z} = \frac{z-\mu_z}{\sigma_z},
    \label{eq:signal_normalization}
\end{equation}
where $\mu_z$ and $\sigma_z$ are the empirical mean and
standard deviation estimated from more than 30 hours
of forwarder operation data (\ref{appendix:empirical_statistics}).
In our implementation, we used the Python library \texttt{DTAIDistance}~\cite{meert2020dtw} for the DTW computation.

\subsubsection{Loss function}
\label{sec:objective_function}

We quantified the discrepancy between the simulated and
experimental signals using the mean squared error (MSE).
For a variable $z$ in experiment $i$, we define
\begin{equation}
    \ell(\tilde{z}_{i}^{\simu}, \tilde{z}_{i}^{\expe}) =
    \frac{1}{K_i}\sum_{k=1}^{K_i}
    \left(
        \tilde{z}_{i,k}^{\simu}
        - \tilde{z}_{i,k}^{\expe}
    \right)^2,
    \label{eq:signal_loss}
\end{equation}
where $\tilde{z}_{i,k}$ denotes the aligned and
normalized signal and $K_i$ is the number of aligned
sample pairs.
The loss function in Eq.~\eqref{eq:full_opt_problem}
is defined as the sum of the speed and fuel rate errors,
\begin{equation}
    \mathcal{L}(X_i^\simu, X_i^\expe) =
    \underbrace{\ell(\tilde{v}_{i}^{\simu}, \tilde{v}_{i}^{\expe})}_{\mathcal{L}_{\mathrm{speed}}}
    +
    \underbrace{\ell(\tilde{q}_{i}^{\simu}, \tilde{q}_{i}^{\expe})}_{\mathcal{L}_{\mathrm{fuel}}},
    \label{eq:experiment_loss}
\end{equation}
where $v$ denotes driving speed and $q$ fuel rate.

The two quantities provide complementary information
about the machine's locomotion dynamics and energy
consumption.
Their sensitivity to different model parameters motivates the staged calibration strategy described in the following section.

\subsection{Staged calibration strategy}
\label{sec:staged_calibration}

\begin{figure}
    \centering
    \includegraphics[width=0.95\columnwidth]{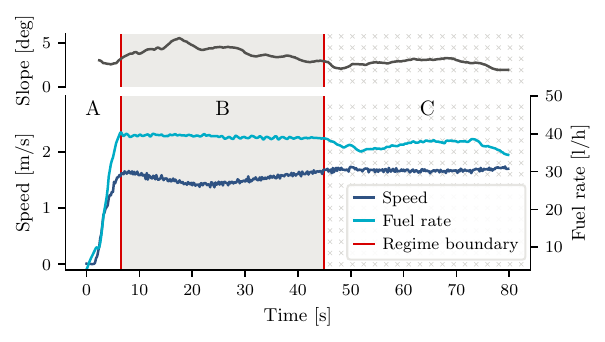}
    \caption{Measured driving speed and fuel rate during an uphill drive from EG3, with the terrain slope along the route. The example illustrates the two operating regimes used in the staged calibration (Section~\ref{sec:staged_calibration}):  power-limited operation (B)  --- the fuel rate is approximately constant while the driving speed varies with slope, and speed-controlled operation (C) --- the driving speed is approximately constant while the fuel rate varies with slope. The initial acceleration phase (A) is not used for calibration.}
    \label{fig:speed_fuel_dynamics}
\end{figure}

The sensitivity of driving speed and fuel consumption
to the model parameters depends on the operating regime.
We distinguish between speed-controlled and torque- or
power-limited operation, as illustrated in Figure~\ref{fig:speed_fuel_dynamics}.

In speed-controlled operation, the drivetrain has
sufficient capacity to maintain the requested speed.
Changes in terrain slope and motion resistance primarily
affect fuel consumption rather than driving speed.
In power-limited operation, the available power constrains
the driving speed, which decreases with increasing
motion resistance while the fuel rate remains approximately
constant.

Most of the road experiments exhibited speed-controlled
operation, with only short periods of power-limited
operation.
We exploited the resulting differences in parameter
sensitivity and decomposed the calibration problem in
Eq.~\eqref{eq:full_opt_problem} into three lower-dimensional
subproblems.

\medskip
\noindent\textbf{Stage I -- Driving speed.}
Under speed-controlled conditions, the driving speed
is primarily determined by the effective wheel radius
and the drivetrain gear ratios.
We calibrate the on-road and off-road effective wheel
radius parameters by minimizing the speed loss,
$\mathcal{L}_{\mathrm{speed}}$, over most of the training data,
only excluding experiments with throttle settings of 90\% or higher and power-limited experiments from EG5.

\medskip
\noindent\textbf{Stage II -- Energy demand and fuel consumption.}
With the effective wheel radius parameters fixed,
we calibrate the rolling resistance, half-load mass,
and fuel model parameters by minimizing the fuel loss,
$\mathcal{L}_{\mathrm{fuel}}$.
We use the same experiments as in Stage I, since these
parameters primarily affect fuel consumption under
speed-controlled conditions.

\medskip
\noindent\textbf{Stage III -- Propulsion limits.}
With the parameters from Stages I and II fixed,
we calibrate the equivalent motor's torque and power
limits by minimizing the
combined speed and fuel loss, $\mathcal{L}$.
We use experiments expected to contain torque- or
power-limited operation, including runs with high
throttle settings, rough terrain, or steep slopes.

\medskip
Each stage is designed to use observations that are
informative about the parameters being calibrated
while being relatively insensitive to the parameters
calibrated in subsequent stages.
This keeps each optimization problem small and makes the results easier to interpret.

\subsection{Validation protocol}
\label{sec:validation_protocol}

The predictive performance of the calibrated simulator
was evaluated on a held-out set of 22 field experiments,
with a combined duration of \qty{51}{min}~\qty{9}{s}.
The validation experiments were reproduced in simulation
using the same procedure as for the calibration
experiments, with all calibrated parameters fixed.

We evaluated the agreement between simulated and experimental driving speed and fuel rate using the loss function defined in Section~\ref{sec:objective_function}.
To assess predictive accuracy independently of the DTW alignment, we also compared the total traversal time and fuel consumption of each experiment.
The latter was obtained by integrating the fuel rate over the original, unwarped time axis.

For both traversal time and total fuel consumption, we report the error in the aggregate over the entire validation set. These metrics are independent of the DTW alignment.

Since the simulated machine follows the recorded route, the validation concerns the machine's locomotion dynamics and fuel consumption along prescribed routes, rather than its ability to reproduce the driver's steering behavior.
Some calibration and validation experiments shared the same terrain environments, and the validation results therefore do not establish generalization to
previously unseen terrains.

\section{Results}
\label{sec:results}

\subsection{Model validation}
In the 22 validation experiments, the simulator predicts driving speed and fuel rate with a mean absolute error of \qty{5.7}{cm/s} and \qty{1.95}{l/h}, corresponding to 9\% and 12\% of the validation set means
(\qty{0.63}{m/s} and \qty{16.4}{l/h}).
Across the \qty{51.2}{min} validation set, the errors partly cancel, giving a relative net error of 1.6\% for traversal time and 2.8\% for fuel consumption, see Table~\ref{tab:cummulative_score}.

\begin{table}[]
    \centering
    \begin{tabular}{c c c c c}
        \toprule
        Dataset &  & Traversal time &  Fuel consumption & Score \\
        \midrule
        \multirow{2}{*}{Train} & Exp. & \qty{101}{min}~\qty{30}{s} &  \qty{27.1}{l} & \multirow{2}{*}{0.071} \\
        \cmidrule{2-4}
        & Sim. & \qty{102}{min}~\qty{21}{s} &  \qty{27.0}{l}&  \\
        \midrule
        \multirow{2}{*}{Validation} & Exp. & \qty{51}{min}~\qty{9}{s} &  \qty{14.0}{l} & \multirow{2}{*}{0.080} \\
        \cmidrule{2-4}
        & Sim. & \qty{50}{min}~\qty{19}{s} &  \qty{13.6}{l} &  \\
        \bottomrule
    \end{tabular}
    \caption{Comparison of cumulative traversal time, fuel consumption, and objective function scores for the training and validation datasets.}
    \label{tab:cummulative_score}
\end{table}

\begin{figure*}
    \centering
    \begin{subfigure}[b]{0.325\textwidth}
        \includegraphics[width=\textwidth]{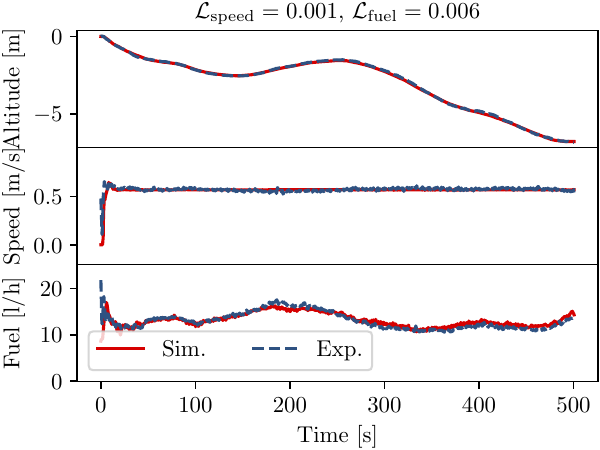}
        \caption{}
        \label{fig:BRJ_gravel_tracks_on_load_full_inch_030-back}
    \end{subfigure}
    \begin{subfigure}[b]{0.325\textwidth}
        \includegraphics[width=\textwidth]{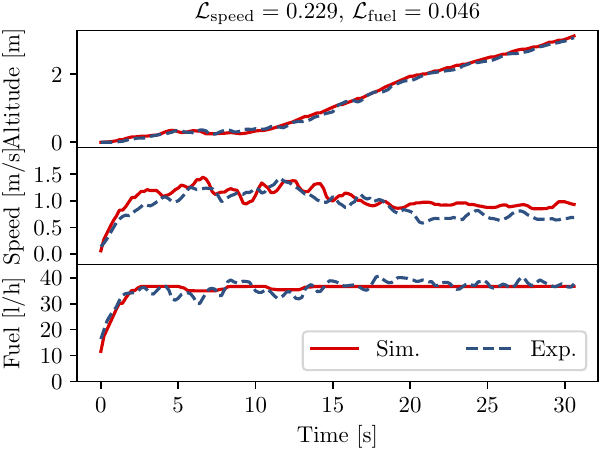}
        \caption{}
        \label{fig:MRV_terrain_tracks_on_load_full_inch_080-uphill}
    \end{subfigure}
    \begin{subfigure}[b]{0.325\textwidth}
        \includegraphics[width=\textwidth]{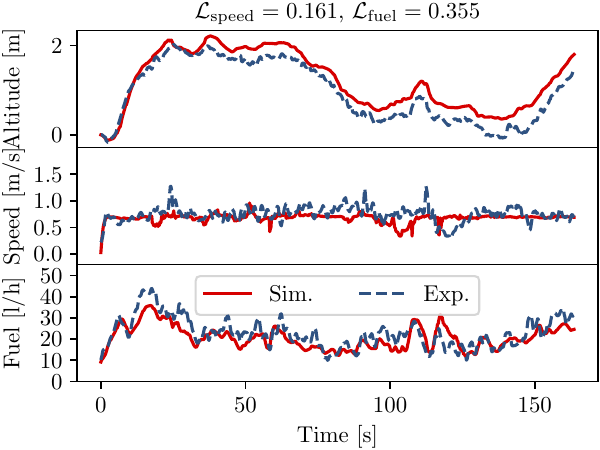}
        \caption{}
        \label{fig:BRJ_terrain_tracks_on_load_full_inch_040-test_circuit-part_A}
    \end{subfigure}
    \caption{Side-by-side comparison of real and simulated experiments from the validation dataset. The altitude is not explicitly included in the objective function but is included here nonetheless as it has a large effect on the dynamics. Each experiment's respective loss is displayed in the figure titles. (a) A road experiment from EG7 with full load and 30\% throttle. Dynamics are clearly throttle-limited. (b) An uphill terrain experiment from EG5 with full load and 80\% throttle. Dynamics are power-limited. (c) A terrain experiment from EG8 with a full load and 40\% throttle. This experiment has the worst objective score in the validation dataset. Note the out-of-sync dip in speed after the \qty{100}{s} mark.}
    \label{fig:validation_timeseries}
\end{figure*}

Time series data from three selected experiments in the validation dataset are shown in Figure~\ref{fig:validation_timeseries}.
In road experiments where the uncertainty in the terrain model is negligible, the simulator replicates the real data with high accuracy (Figure~\ref{fig:BRJ_gravel_tracks_on_load_full_inch_030-back}). As expected, accuracy is lower in terrain experiments; however, the simulator still captures much of the machine's dynamics, including the power-limited behavior in a steep uphill slope shown in Figure~\ref{fig:MRV_terrain_tracks_on_load_full_inch_080-uphill}.
Even in the worst-performing experiment, shown in Figure~\ref{fig:BRJ_terrain_tracks_on_load_full_inch_040-test_circuit-part_A}, the simulator captures many of the larger features in the reference data.
In the case of Figure~\ref{fig:BRJ_terrain_tracks_on_load_full_inch_040-test_circuit-part_A}, the driver briefly released the throttle pedal while clearing a large boulder, resulting in a temporary drop in speed.
Because the throttle input was replayed in real time, such events can lead to desynchronization if the simulated machine has not progressed as far as the real machine at the same time.

In terms of the loss function, the simulator achieves a score of 0.080 on the validation set, compared to 0.071 on the training set. The difference can largely be attributed to a different mix of on- vs off-road conditions between the two datasets, with a 60--40 split in the training set vs a 40--60 split in the validation set, duration-wise.

\subsection{Calibration performance}
The multi-stage calibration was compared with a reference single-stage optimization in which all parameters were optimized simultaneously.
For a comparable budget of approximately 205 simulated hours, the multi-stage approach typically reached a 33\% lower loss than the single-stage approach on the training set.

\subsection{Track model ablation}
\label{sec:results_obstacle}
We ablate the bogie track model to examine its effect on the simulator's predictive performance. To do this, we removed the track from the simulator, redistributed its mass to the wheels, and repeated the full calibration procedure. We refer to these two configurations as the \textit{explicit} and \textit{implicit} track models, respectively.

Unexpectedly, we find that the explicit track model does not improve predictive performance in terms of the objective score. The calibrated implicit model scores 0.067 on the validation set, compared to 0.080 for the explicit model.

To understand how the two configurations differ in dynamics, we use the obstacle experiments from EG2, which were designed to isolate machine--obstacle interactions.
These experiments consisted of a bundle of timber placed across the driven route, which the forwarder traversed on an otherwise flat terrain.
These experiments were originally excluded from the calibration process because they were collected using a transmission mode different from the one we calibrate for.
A different transmission mode means a different engine- and driving speed for the same throttle input, as well as a different fuel consumption, so simulation and experiment are not directly comparable.
We can nonetheless use these experiments as a qualitative reference.

\begin{figure*}
    \centering
    \includegraphics[width=0.95\textwidth]{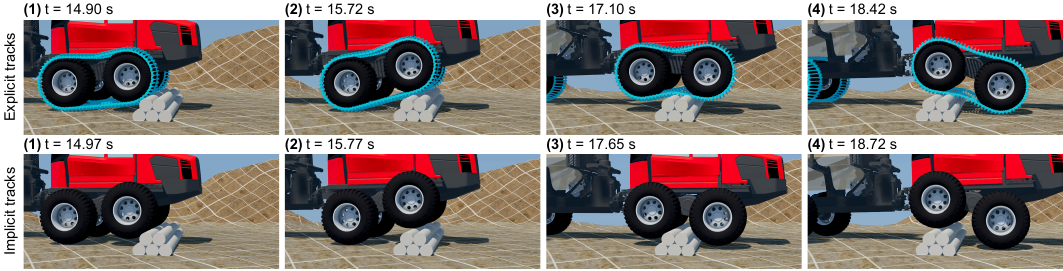}
    \caption{Sequence of snapshots of the front bogie passing the obstacle, with and without explicit track modelling.}
    \label{fig:obstacle_sequence}
\end{figure*}

\begin{figure}  
    \centering
    \includegraphics[width=\columnwidth]{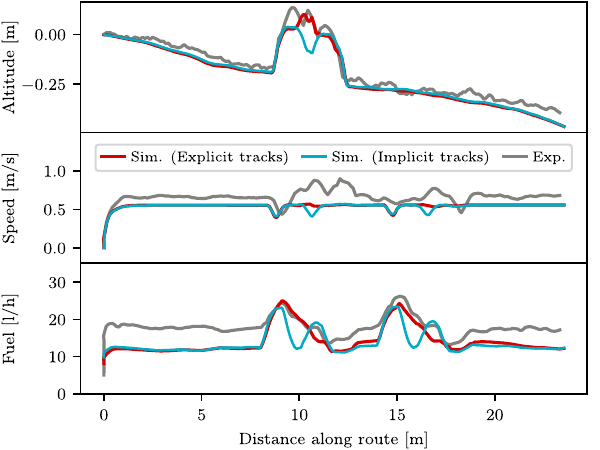}
    \caption{Time series data from an obstacle traversal experiment with half full load and 30\% throttle. We compare three cases: the real machine, simulation with an explicit track model, and a simulation without the explicit track model. Note that the real machine used a different transmission mode than the simulator for this experiment, hence the steady-state offsets.}
    \label{fig:track_no_track_comparison}
\end{figure}

The effect of using the explicit track model is most clearly visible in the sequences in Figure~\ref{fig:obstacle_sequence}, and the altitude curves in the top row of Figure \ref{fig:track_no_track_comparison}.
With the implicit track model, the chassis drops as the log bundle passes between the bogie wheels, effectively forcing it to climb the same obstacle twice. This produces a twin peak in altitude and a corresponding double peak in fuel rate.
With explicit track modelling, each bogie climbs the obstacle once, but has to lift the center of mass higher. This results in broad single peaks in fuel rate for the front and rear bogie pairs, similar in shape to the real machine's fuel consumption.
The differences in dynamics have little effect on the cumulative traversal time and fuel consumption: the two configurations differ by only \qty{0.5}{s} in traversal time and \qty{2}{ml} in fuel consumption.
The results were similar for the other obstacle experiments in EG2.

The benefits of explicit track modelling are most pronounced for
obstacles narrow enough to fit between the bogie wheels and high
enough to affect chassis motion. Although such obstacles are
underrepresented in our field data, they occur in real forestry
operations, motivating our choice to retain the explicit track model.

\section{Discussion}
\label{sec:discussion}

The distinction between the intrinsic mechanics of the machine and its interaction with deformable terrain allows the latter to be addressed as a complementary modelling problem.
However, effective motion resistance parameters may absorb losses associated with unresolved physical processes, requiring recalibration when extending the model to deformable terrain.

The track ablation study illustrates that the required model fidelity depends on the quantities of interest and their spatial and temporal scales.
Explicit track modelling improves the representation of local obstacle traversal dynamics but has little influence on cumulative traversal time and fuel consumption in the experiments considered.
Some physical effects of the tracks may be captured implicitly by the calibrated model parameters.
The adequacy of the simplified model may not extend to soft ground, where tracks influence load distribution, sinkage, and traction.

The staged calibration exploits knowledge of the dominant physical mechanisms in different operating regimes.
Predictive accuracy, however, does not imply parameter identifiability.
Vehicle mass, rolling resistance, and powertrain efficiency can partly compensate for one another under steady driving on level ground.
The calibrated parameters should therefore be interpreted as effective model parameters rather than independent estimates of physical properties.

The smaller aggregate errors compared with the instantaneous errors indicate partial error cancellation across experiments.
Uncertainties in terrain reconstruction and spatial discrepancies arising from time-based replay of throttle inputs may contribute to prediction errors in rough terrain.
The partial overlap in terrain environments between calibration and validation also limits conclusions regarding generalization to unseen terrain.

\section{Conclusion}
\label{sec:conclusion}

A multibody simulation model of a forwarder was developed and validated using operational machine data without requiring detailed knowledge of individual powertrain components.
Across 22 validation experiments, cumulative traversal time and fuel consumption were underestimated by 1.6\% and 2.8\%, respectively, with mean absolute errors  of \qty{5.7}{cm/s}~(9\%) and \qty{1.95}{l/h}~(12\%).

The calibrated model is publicly available in the open
OpenPLX format and currently requires AGX Dynamics
for execution.

\vspace{1em}
\noindent\textbf{Declaration of competing interest}
\vspace{0.5em}

Sofi Nordstr\"om, H\aa kan Grahn, Viktor Wiberg, Erik Wallin, and Martin Servin are affiliated with Algoryx AB, which develops the simulation software used
in this work. Andreas Gr\"onlund is affiliated with Komatsu Forest AB.
The authors declare no other competing interests.

\vspace{1em}
\noindent\textbf{Declaration of generative AI and  AI-assisted \\ technologies in the writing process}
\vspace{0.5em}

\noindent
Generative AI tools were used throughout the study, for brainstorming, software development and  reviewing, as well as writing and editing of the manuscript.
The authors used ChatGPT (OpenAI; GPT-4o through GPT-6) and Claude (Anthropic; Opus~5.5 and Sonnet~5.5).
The authors reviewed and edited all content as needed and take full responsibility for the content of the publication.

\vspace{1em}
\noindent\textbf{Acknowledgements}
\vspace{0.5em}

The present work has in part been funded by Mistra Digital Forest Grant DIA 2017/14 \#6 supported in part by Horizon Europe Project XSCAVE under Grant 101189836, and the Wallenberg AI, Autonomous Systems and Software Program (WASP) funded by the Knut and Alice Wallenberg Foundation.
The computations were enabled by resources provided by the Computational Forestry Lab infrastructure funded by the Kempe Foundations and supported by HPC2N at Umeå University.

\bibliography{ref} %

\appendix

\section{Path Tracking Algorithm}
\label{appendix:path_tracking}
\begin{figure}[hb]
    \centering
    \includegraphics[width=\linewidth]{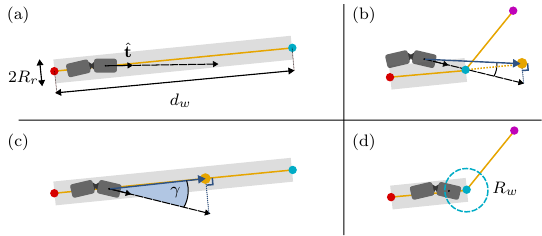}
    \caption{Route tracking}
    \label{fig:route_tracking}
\end{figure}

To make the simulated forwarder follow the same route as the real machine, we use a simple follow-the-carrot style route tracking algorithm. The algorithm is described in Algorithm \ref{alg:route-tracking} and illustrated in Figure~\ref{fig:route_tracking}. It works by splitting the route into linear segments of equal length $d_w$.
Only one route segment is active at a time (indicated by an amber line and red and cyan endpoints in the figure).
At each time step the machine future position $\mathbf{r}_\sub{future}$ is estimated using the current position, the yaw angle, and a look-ahead distance $\ell_{LA}$.
If the future position is within a radius $R_r$ of the route segment (case (a) in the figure) then no course adjustment is needed and we just decay the turn rate to make it approach 0.
If the future position is outside the route segment, then the future position is projected orthogonally onto the segment, and the projected point $\mathbf{r}_\sub{proj}$ becomes the ``carrot point'', \textit{i.e.}, the target to follow.
The vehicle's turn rate is set to be proportional to the (signed) angle between the relative positions $\mathbf{r}_\sub{future} - \mathbf{r}_{xy}$ and $\mathbf{r}_\sub{proj} - \mathbf{r}_{xy}$.

If the estimated future position reaches beyond the segment endpoint, then the active segment is extrapolated (Case (b) in the figure).
When the machine comes within $R_w$ of the target waypoint (cyan) (Case (d) in the figure), or, is closer to the next waypoint (magenta) than it is to the start waypoint (red), then the current segment (red--cyan) is marked as completed, and we move on to the next (cyan--magenta).
This is the $\sub{UpdateSegment}()$ step in Algorithm \ref{alg:route-tracking}.
The route tracker algorithm runs every timestep until all segments have been marked as completed.

\begin{algorithm}[H]
\caption{Forwarder Route Tracking}
\begin{algorithmic}[1]
\Require Vehicle, Route segments, Route radius $R_r$, Look-ahead distance $\ell_{LA}$, Waypoint radius $R_w$, Turn gain $k$, Turn decay rate $\alpha$
\Procedure{OnStep}{}
    \State $\mathbf{r}_{xy}$ $\gets$ get2DPosition(vehicle)
    \State $\psi\gets$ getYaw(vehicle)
    \State UpdateSegment($\mathbf{r}_{xy}$, $R_w$)
    \State $\mathbf{r}_{\sub{future}}$ $\gets$ EstimateFuturePosition($\mathbf{r}_{xy}, \psi,\ell_{LA}$)
    \If{distanceToRoute($\mathbf{r}_\sub{future}$) $>$ $R_r$}
        \State $\mathbf{r}_\sub{proj}$ $\gets$ projectOntoRoute($\mathbf{r}_\sub{future}$)
        \State $\gamma \gets$ signedAngle($\mathbf{r}_\sub{future} - \mathbf{r}_{xy}$, $\mathbf{r}_\sub{proj} - \mathbf{r}_{xy}$)
        \State vehicle.setTurnRate($-k\gamma$)
    \Else
        \State $\dot{\beta}\gets$ vehicle.getTurnRate()
        \State vehicle.setTurnRate($\alpha\dot\beta$)
    \EndIf
\EndProcedure
\end{algorithmic}
\label{alg:route-tracking}
\end{algorithm}

\section{List of experiments}
\label{app:experiments}
\begin{figure*}
    \centering
    \includegraphics[width=0.9\linewidth]{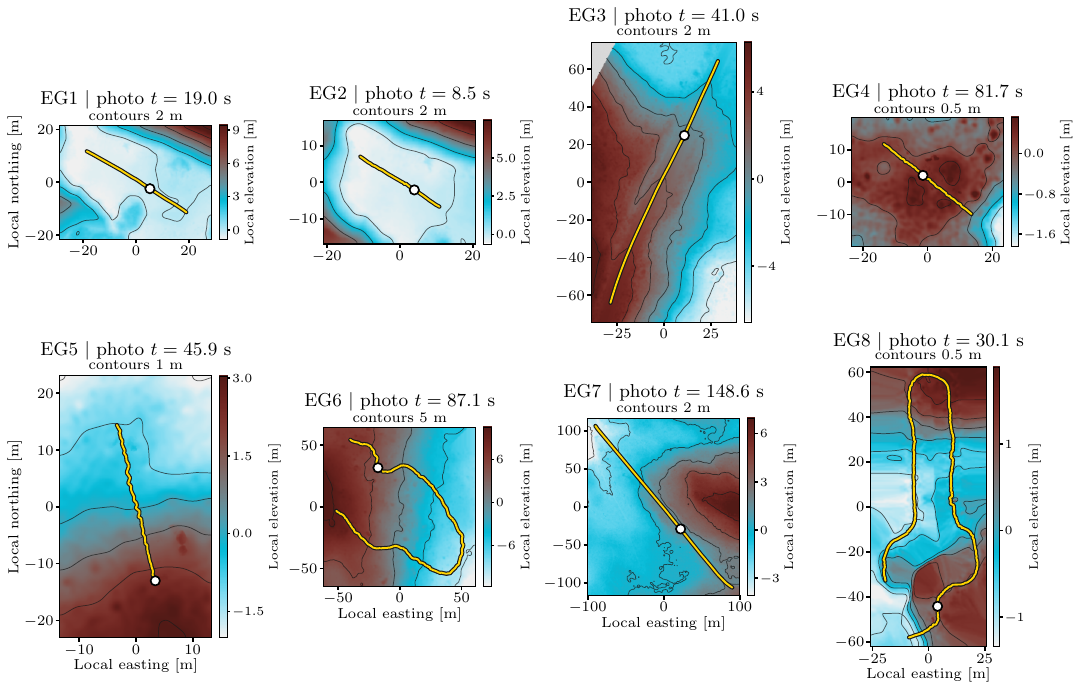}
    \caption{Routes for the experiments EG1--EG8 with terrain heightmaps. Snapshots are indicated by white markers.}
    \label{fig:routes_snapshots}
\end{figure*}

Table~\ref{tab:calibration_experiments} summarizes the structured experiments used for calibration.
The corresponding routes and terrain height\-maps are shown in Figure~\ref{fig:routes_snapshots}.
\begin{table*}[h]
    \centering
    \caption{Compiled list of structured experiments used for calibration and validation. The experiments are collected into experiment groups, EG, for brevity. Groups EG1--EG6 were collected during the 2023 campaign, and EG7 and EG8 in 2024. For a complete list of individual experiments, we refer to the publicly available dataset\cite{Lundbaeck2026}. $\dagger$ indicates groups where not all combinations were conducted, either because of time-limitations or to avoid causing harm to the driver or machine. Similarly, * indicates that some combinations were excluded from the dataset after the fact, either due to being driven using the wrong transmission mode, or because the drivers misunderstood the instructions. }
    \label{tab:calibration_experiments}
    \begin{tabularx}{\textwidth}{l l Y l l Y}
        \toprule
        \textbf{Group} &
        \makecell[l]{\textbf{Surface} \\ \textbf{material}} &
        \textbf{Description} &
        $N$ &
        \makecell[l]{\textbf{Combined} \\ \textbf{duration}} &
        \textbf{Variations} \\
        \midrule
        EG1
        & Compacted sand
        & \qty{50}{m} flat ground.
        & 33
        & \qty{20}{min}
        & \makecell[tl]{load $\in \{\textrm{empty}, \textrm{half}, \textrm{full}\}$, \\ throttle $\in \{10\%, 20\%,\ldots, 100\%\}$} \\[4pt]
        \midrule
        EG2
        & Compacted sand
        & Same as in EG1 but with the log bundle obstacle placed halfway
        & 4
        & \qty{3}{min}
        & \makecell[tl]{load $\in \{\textrm{empty}, \textrm{half}, \textrm{full}\}$, \\ throttle $\in \{30\%, 100\%\}$}$\dagger$$*$ \\[4pt]
        \midrule
        EG3
        & Gravel
        & \qty{120}{m} gravel road with an average/maximum slope of $3^\circ$/$5^\circ$
        & 14
        & \qty{35}{min}
        & \makecell[tl]{load $\in \{\textrm{empty}, \textrm{half}, \textrm{full}\}$, \\ throttle $\in \{30\%, 60\%, 100\%\}$, \\
        direction $\in \{\textrm{uphill, downhill}\}$
        }$*$ \\[4pt]
        \midrule
        EG4
        & Terrain
        & \qty{30}{m} flat terrain segment
        & 9
        & \qty{15}{min}
        & \makecell[tl]{load $\in \{\textrm{empty}, \textrm{half}, \textrm{full}\}$, \\ throttle $\in \{10\%, 30\%, 50\%\}$} \\[4pt]
        \midrule
        EG5
        & Terrain
        & \qty{30}{m} uphill terrain segment with average/maximum slope of $6^\circ$/$9^\circ$
        & 8
        & \qty{9}{min}
        & \makecell[tl]{load $\in \{\textrm{empty}, \textrm{full}\}$, \\ throttle $\in \{10\%, 20\%,\ldots, 80\%\}$}$\dagger$ \\[4pt]
        \midrule
        EG6
        & Terrain
        & \qty{310}{m} test circuit with very rough terrain. Features multiple natural obstacles along the path.
        & 2
        & \qty{19}{min}
        & \makecell[tl]{load $\in \{\textrm{empty}, \textrm{half}, \textrm{full}\}$, \\ throttle $\in \{10\%, 30\%, 50\%\}$} \\[4pt]
        \midrule
        EG7
        & Gravel
        & \qty{270}{m} gravel road with minor changes in elevation
        & 6
        & \qty{29}{min}
        & \makecell[tl]{load $\in \{\textrm{empty}, \textrm{full}\}$, \\ throttle $\in \{30\%, 60\%, 100\%\}$, \\
        tracks $\in \{\textrm{on}, \text{off}\}$}$\dagger$ $*$\\[4pt]
        \midrule
        EG8
        & Terrain
        & \qty{260}{m} test circuit featuring minor changes in elevation and two large obstacles.
        & 7
        & \qty{54}{min}
        & \makecell[tl]{load $\in \{\textrm{empty}, \textrm{full}\}$, \\ throttle $\in \{20\%, 30\%, 40\%\}$, \\
        tracks $\in \{\textrm{on}, \text{off}\}$}$*$ \\[4pt]
        \bottomrule
    \end{tabularx}
\end{table*}

\section{OpenPLX model}
The principal model definition files, \path{forwarder895.openplx} and
\path{forwarder_drivetrain.openplx}, are available in the
\href{https://github.com/Algoryx/agxcave/tree/main/agxcave/agxenvs/assets/KomatsuForwarder/openPLX}{OpenPLX model directory} of the AGX Cave repository.

\section{Mass distribution} \label{appendix:mass_distribution}
The nominal mass distribution used for scaling the
individual body masses during calibration is given
in Table~\ref{tab:mass_distribution}.
\begin{table}[htbp]
    \centering
    \caption{Nominal mass distribution of the forwarder model. Bodies of the same type are grouped, with $n_\mathrm{RB}$ the number of rigid bodies per row. The Share column shows the percentage of the total mass for each group. All machine body masses are scaled uniformly such that the mass distribution is conserved.
    Inertia tensors are computed from each body's geometry assuming uniform density. The steel tracks and the timber load are not included in the total mass. The 17 crane rigid bodies are merged into one during calibration.}
    \label{tab:mass_distribution}
    \begin{tabularx}{\linewidth}{@{}l c r X@{}}
        \toprule
        Component & $n_\mathrm{RB}$ & Share (\%) & Included \\
        \midrule
        Front frame      & 1  &  40.8 & Frame, engine, hydrostatic motor, steel reinforcements, blade. \\
        \midrule
        Rear frame       & 1  &   23.2 & Frame, steel                                         reinforcements \\
        \midrule
        Bogie swings     & 4  &   15.7 & 4 bogies \\
        \midrule
        Wheels           & 16 &   12.6 & 8 tires, 8 rims \\
        \midrule
        Crane            & $17\to1$ &  6.5 & Base, arms, extension, cylinders
                                                 and rods, rotator, grapple \\
        \midrule
        Articulation     & 5  &   1.2 & Articulation joint, two hydraulic cylinders \\
        \bottomrule
    \end{tabularx}
\end{table}

\section{Bayesian Optimization settings} \label{appendix:bo_details}
Our Bayesian optimization framework was implemented using the Ax library, which in turn utilizes BoTorch.

We used single objective optimization with up to $q=10$ parallel evaluations. For the BO-iterations we used the default settings, which for continuous optimization use a standard \texttt{SingleTaskGP} model of the objective function, fitted via Maximum A Posteriori (MAP) estimation.
For the results presented in this paper, we used \\ \texttt{qLogNoisyExpectedImprovement} as the acquisition function, but we also tested \texttt{qUpperConfidenceBound} with similar results. For all optimization runs, we used $10N_p$ initial random samples, where $N_p$ is the number of parameters being optimized.

\section{Calibrating the track-free configuration} \label{appendix:track_free}
The dataset contains only \qty{27}{min} of structured experiments with the bogie tracks removed, and the data only covers a single stretch of road and a single terrain route.
To calibrate the track-free configuration, we assume that most of the parameters can be shared between the two configurations: Measured wheel rotations and vehicle speed suggest that the effective wheel radius is the same, and the engine parameters should be independent of the tracks.
Only the rolling resistance is expected to (possibly) differ, and we therefore redefine Eq.~\eqref{eq:rolling_resistance} as
\begin{equation}
        \tau_\sub{rr} = -(\mu_\sub{rr} - \Delta\mu_\sub{rr} \mathbbm{1}) (1 + (k_\sub{rr} - \Delta k_\sub{rr} \mathbbm{1})\omega_\sub{w}) N R,
    \label{eq:rolling_resistance_redefined}
\end{equation}
where $\mathbbm{1}$ is the indicator function evaluating to 1 if the tracks are removed and 0 otherwise, and $\Delta\mu_\sub{rr} \leq \mu_\sub{rr}$ and $\Delta k_\sub{rr} \leq k_\sub{rr}$ are the rolling resistance discount parameters for the track-free configuration. The remaining parameters are shared between the two configurations.

We calibrated the discount parameters on all available track-free data and found that $\Delta\mu_\sub{rr} = 0.017$ and $\Delta k_\sub{rr} = \qty{0.175}{s}$ (\textit{i.e.} no net dynamic effects) gave the best agreement with the reference data, with a score of 0.077. This is comparable to the validation score of 0.080 for the track-equipped configuration.

\section{Summary statistics for z-score normalization} \label{appendix:empirical_statistics}
Table~\ref{tab:normalization_statistics} lists the
empirical means and standard deviations estimated
from more than 30 hours of forwarder operation data
and used for z-score normalization.

\begin{table}[h]
    \centering
    \begin{tabular}{l c c}
        \toprule
        & Mean & Std.~dev. \\
        \cmidrule{2-3}
        Speed [m/s] & 0.731 & 0.410 \\
        \midrule
        Fuel rate [l/h] & 18.8 & 8.17 \\
        \bottomrule
    \end{tabular}
    \caption{Empirical summary statistics used for z-score normalization}
    \label{tab:normalization_statistics}
\end{table}

\end{document}